\documentclass[11pt]{article}
\usepackage[utf8]{inputenc}
\usepackage[T1]{fontenc}
\usepackage{siunitx}
\usepackage{enumitem}
\usepackage{amsthm}
\usepackage{amsmath}
\usepackage{amssymb}
\usepackage{mathtools}
\usepackage[margin=1in]{geometry}

\newtheorem{theorem}{Theorem}[section]
\newtheorem{lemma}[theorem]{Lemma}
\newtheorem{definition}[theorem]{Definition}
\newtheorem{remark}[theorem]{Remark}

\begin{document}

\title{Rigidity of Associative Interval Composition and the Lorentzian Quadratic Form}

\author{Ray D. Sameshima\\
Physics Department,\\
New York City College of Technology,\\
The City University of New York,\\
300 Jay Street,\\
Brooklyn, New York 11201, USA\\[0.5em]
\small Also at: Department of Physics,\\
\small College of Arts and Sciences,\\
\small New York Institute of Technology,\\
\small 1855 Broadway,\\
\small New York, New York 10023, USA\\[0.5em]
\small Corresponding author: \texttt{rsameshima@citytech.cuny.edu}}

\date{December 26, 2026}

\maketitle

\begin{center}
    \small
    Accepted for publication in the \emph{Journal of Mathematical Physics}.\\
    This is the author's accepted manuscript;
    the final published version and DOI are forthcoming.
\end{center}

\begin{abstract}
    This paper establishes a rigidity result for scalar interval composition in a causal-order observer framework.
    Observers are finite chains equipped with finite-resolution valuations; arbitrarily fine but finite refinements yield dense local valuation sets whose completions provide effective continuous domains.
    On the completed valuation domain, we postulate an associative, cancellative, and continuous scalar composition law together with the identity condition and one-sided scale covariance.
    Acz\'el's General Representation Theorem gives an additive generator, while the two additional conditions -- the identity condition and scale covariance assumption -- force this generator to be logarithmic.
    Consequently, the scalar composition is ordinary multiplication up to a positive normalization. 
    Under the canonical symmetric and antisymmetric decomposition induced by observer-exchange, this multiplicative law becomes the Lorentzian quadratic form. 
    The dimensionless ratio \(\beta = \dfrac{\Delta x}{\Delta t}\) satisfies \(\left|\beta\right| < 1\), with \(\left|\beta\right| = 1\) arising as the scale-invariant boundary of the positive interval-pair domain.
\end{abstract}

\section{Introduction}
    Standard formulations of special relativity treat the invariant speed of light and the Lorentzian geometry encoded by the Minkowski quadratic form as fundamental.
    While this framework is physically successful, it leaves open a structural question: why should temporal and spatial coordinates enter the invariant quadratic form with opposite signs?
    In particular, can this relative negative sign be obtained from more primitive causal and algebraic principles rather than introduced as part of the geometric starting point?

    Alternative approaches, such as those pioneered by Sorkin~\cite{sorkin2005causal} and Henson~\cite{henson2009causal}, attempt to ground the properties of timespace in an underlying causal structure.
    In these causal set frameworks, geometry is emergent, and the discrete nature of the poset is intended to provide a bridge to the continuum limit~\cite{eichhorn2014spectral}.
    Most notably, the ``influence theory'' developed by Knuth and Bahrenyi~\cite{knuth2010derivation, knuth2014potential} models events as elements of a partially ordered set, from which timespace structure emerges via consistent valuation of causal relations.
    This perspective aligns with Bondi's $k$-calculus~\cite{bondi1964relativity}, which uses the scaling of causal message exchange to define relativistic intervals.

    The present work focuses on a more specific functional-equation problem. 
    Given observer-induced interval valuations, which assumptions guarantee an additive representation of their scalar composition, and which additional condition forces that representation to be logarithmic? 
    We isolate one-sided scale covariance as the decisive rigidity assumption in this second step.
   
    We model the underlying causal structure as a partially ordered set \(X\), observed through finite chains equipped with real finite-resolution valuations.
    Every individual observer and every refinement remains finite.
    We assume, however, arbitrarily fine but finite refinability: any prescribed valuation resolution can be reached by a sufficiently fine yet still finite refinement.
    On a fixed compact valuation interval, the union of these same-unit finite refinements is dense, and its completion provides the effective continuous domain used below.
    Thus, \emph{no} continuum topology is imposed on \(X\), and \emph{no} individual observer is treated as continuous.
    Although motivated by causal-set constructions, we do \emph{not} impose local finiteness on \(X\).
    Finiteness is instead imposed operationally: every observer and every individual refinement is a finite chain, while arbitrarily fine finite refinements are permitted.

    Given interval data from a pair of observers, we further postulate a scalar composition \(\circ\) of the two interval valuations on the completed valuation domain.
    If this scalar composition satisfies associativity, cancellativity, and continuity, we can apply Acz\'el’s General Representation Theorem~\cite{aczel1948operations,aczel1987short} and its modern refinements~\cite{craigen1989associativity} from the theory of functional equations: \(\circ\) admits an additive generator.
    Consequently, \(\circ\) is commutative.
    We add two more postulates -- the identity condition and one-sided scale covariance on completed valuations -- to obtain the multiplicative scalar law.
    Note that both continuity and one-sided scale covariance assertions are \emph{independent} of finite refinement.
    
    Under these assumptions, Acz\'el's representation theorem first yields an additive generator.
    The identity condition together with one-sided scale covariance then forces the generator function: \(gx = g1 + \alpha \ln x, \alpha \neq 0\), and hence \(\Delta p \circ \Delta q = \kappa \Delta p \Delta q, \kappa > 0\), where \(\Delta p\) and \(\Delta q\) are the numerical interval valuations assigned by synchronized observers \(P\) and \(Q\), respectively.
    The observer-exchange involution \(P \leftrightarrow Q\) canonically yields the symmetric and antisymmetric components \(\Delta t = \dfrac{\Delta p + \Delta q}{2}\) and \(\Delta x = \dfrac{\Delta p - \Delta q}{2}\).
    With the calibration \(1 \circ 1 = 1\), the resulting normalized scalar law takes Lorentzian quadratic form:
    \begin{equation}
        \Delta p \circ \Delta q 
        =
        \left(\Delta t\right)^2 - \left(\Delta x\right)^2.
    \end{equation}
    This equation summarizes the central structural result: the multiplicative scalar law becomes Lorentzian in symmetric and antisymmetric observer-exchange components.
   
    The associated dimensionless ratio \( \beta = \dfrac{\Delta x}{\Delta t}\) is bounded: \(\left|\beta \right| < 1\).
    The boundary \(\left|\beta\right| = 1\) is invariant under scaling, and independent of \(\kappa\).
    Thus the bound \(\left|\beta\right| < 1\) is \emph{not} inserted separately into the scalar-composition postulates.
    It follows from the positivity of the interval pair.
    Under the standard \(k\)-calculus interpretation of \(\beta\) as relative velocity, the boundary \(\left|\beta\right|=1\) corresponds to the invariant-speed limit.

    The construction does not determine spatial dimensionality: the observer-exchange antisymmetric sector supplies only a single signed spatial separation \(\Delta x\), with no structure from which additional spatial directions can be reconstructed.
    The single temporal coordinate \(\Delta t\), by contrast, reflects the scalar one-dimensional local clock valuation assigned to each observer and is part of the observer model rather than a derived statement about the dimensionality of physical time.
    The result is therefore a conditional rigidity theorem: causal order supplies the observer and interval framework, while the explicitly stated scalar-composition, regularity, identity condition, and scale covariance assumptions select the multiplicative interval law; observer exchange then induces the Lorentzian quadratic form.
    
\section{Causal-Order Framework}
    To analyze the structural difference between temporal and spatial coordinates, we take causal order as the primitive structure.
    In this section, we formalize the universe as a partially ordered set of events. 
    By defining observers as chains within this poset, we establish a coordinate-free basis for measurement that relies solely on the counting of discrete steps.
    The event set \(X\) is \emph{not} assumed to satisfy either global finiteness or causal-set local finiteness.
    Finiteness is imposed only operationally: each observer chain and each individual refinement is finite.
    The argument below does \emph{not} assign a continuous structure to the event set itself; the continuous structure is introduced only at the level of completed observer valuations.

\subsection{Event Postulates}

    We assume that the universe is a poset of events and observers sample causal order through finite chains and finite-resolution valuations.
    For any two events $x$ and $y$, we write $y > x$ if and only if event $y$ can be causally influenced by event $x$.
    In other words, $y > x$ if and only if $y$ lies in the causal future of $x$.

    \begin{definition}[The Partial Order of Causal Influence]

        Causal influence among events is modeled as a strict partial order $>$.
        We assert the following fundamental properties:
        \begin{description}
            \item[Irreflexivity]
            For any event $x$, $\lnot (x > x)$.
            This excludes causal loops at the fundamental level.

            \item[Transitivity]
            For any events $x,y,z$, if $y>x$ and $z>y$, then $z>x$.
            This ensures that causal influence propagates consistently through the network of events.
            
        \end{description}

        Defining $y \geq x$ to mean $y > x$ or $y = x$ induces a partial order satisfying reflexivity, antisymmetry, and transitivity.
        We denote the partially ordered set of events as $(X,\geq)$.
        There may exist pairs of events in $X$ that are not comparable; such incomparability provides the structural basis for the notion of spatial separation.
        
    \end{definition}

\subsection{Observers}

    In this framework, an observer is not a point-like entity but a finite chain of events.

    \begin{definition}[Observers]
    \label{Observers}
        An observer in $(X,\geq)$ is a finite totally ordered subset.
        This chain represents a worldline consisting of a finite set of ``ticks.''
        
    \end{definition}

    \begin{definition}[Valuation and Resolution]
    \label{ValuationAndResolution}
        Let \(P \coloneqq \left\{p_0, p_1, \ldots, p_N\right\} \subset (X,\geq)\) be an observer such that \(p_j > p_{j-1}\) for each \(j \in \{1,2,\ldots,N\}\).
        A valuation with resolution \(\epsilon>0\) is a strictly order-preserving map \(v \colon P \to \mathbb{R}\) whose image is finite and satisfies \(v_{j} - v_{j-1} = \epsilon\) for each \(j \in \{1,2,\ldots,N\}\), where \(v_j \coloneqq vp_j\).
        For a finite observer chain, these labels constitute the finite ticks of the observer's local clock.
        The continuous completion used below is \emph{not} part of an individual finite valuation; it is introduced from the family of finite refinements in Definition~\ref{LocalCompletionOfObserverValuation}.

        The numerical origin and scale of an observer's local clock are not fixed universally.
        Accordingly, for two selected endpoints of an observer, their valuations may be chosen between a pair of arbitrary real numbers \(a < b\).
        Once these endpoints are fixed, however, the subsequent refinement is carried out on the fixed compact valuation interval \(I = \left[a,b\right] \subset \mathbb{R}\).
        Thus, the freedom to choose a measurement interval should be distinguished from the domain used in any particular refinement procedure.
    \end{definition}

    \begin{definition}[Finite Refinement and Valuation-Scale Action]
    \label{FiniteRefinementAndValuationScaleAction}
        Let \(P = \left\{p_0 < p_1 < \cdots < p_N\right\} \subset X\) be an observer with valuation \(v \colon P \to \mathbb{R}\) of uniform resolution \(\epsilon>0\).
        Let \(\lambda \in \mathbb{N}_+\).
        A \(\lambda\)-refinement of \(P\) is a finite observer \(P^{(\lambda)} = \left\{ p_0^{(\lambda)}< p_1^{(\lambda)}< \cdots < p_{N\lambda}^{(\lambda)} \right\} \subset X\) such that \(p_{j\lambda}^{(\lambda)} = p_j, j \in \{0,1,\ldots,N\}\).
        Thus \(P \subset P^{(\lambda)} \subset X\), so the original observer events are retained, and the refinement adds events already in \(X\).

        On \(P^{(\lambda)}\), let
        \begin{equation}
            \widehat{v^{(\lambda)}} \colon P^{(\lambda)} \to \mathbb{R}
        \end{equation}
        denote the refined valuation expressed in the same numerical unit as \(v\), characterized by
        \begin{equation}
            \widehat{v^{(\lambda)}} p_{j\lambda}^{(\lambda)}
            =
            vp_j,
            \qquad
            \widehat{v^{(\lambda)}} p_{k}^{(\lambda)}
            -
            \widehat{v^{(\lambda)}} p_{k-1}^{(\lambda)}
            =
            \frac{\epsilon}{\lambda},
        \end{equation}
        for \(j \in \{0,1,\ldots, N\}\) and \(k \in \{1,2,\ldots, N\lambda\}\).
            
        Every such refinement remains finite, and we assume that a \(\lambda\)-refinement exists for every \(\lambda \in \mathbb{N}_+\).

        The same physical interval may instead be expressed numerically in the finer valuation unit.
        On interval differences, this change of numerical scale is represented by
        \begin{equation}
        \label{eqOfScalarAction}
            S_\lambda \colon \mathbb{R}_+ \to \mathbb{R}_+,
            \qquad
            r \mapsto \lambda r.
        \end{equation}
        Thus, if \(\Delta \widehat{v^{(\lambda)}} = \widehat{v^{(\lambda)}} p' - \widehat{v^{(\lambda)}} p\) for \( p,p' \in P^{(\lambda)}\), then its numerical value in the finer unit is
        \begin{equation}
            \Delta v_\lambda 
            = S_\lambda \left( \Delta \widehat{v^{(\lambda)}} \right) 
            = \lambda \Delta \widehat{v^{(\lambda)}}. 
        \end{equation}
        If both \(p\) and \(p'\) are retained observer events, namely \(p, p' \in P\) then
        \begin{equation}
            \Delta v_\lambda  = \lambda \left( vp' - vp\right).
        \end{equation}

        For integer \(\lambda\), a \(\lambda\)-refinement supplies the finer valuation unit \(\dfrac{\epsilon}{\lambda}\), and the associated change of numerical interval readings is represented by \(S_\lambda\).
        After passage to the completed valuation domain of Definition~\ref{LocalCompletionOfObserverValuation}, we admit the same multiplicative valuation-scale action \(S_\lambda\) for arbitrary \(\lambda > 0\).
        This action changes only the numerical unit in which interval valuations are expressed; it does \emph{not} act on the elements or order relation of \(X\).

        We assume arbitrarily fine but finite refinability: for every prescribed \(\delta>0\), there exists \(\lambda \in \mathbb{N}_+\) such that \(\dfrac{\epsilon}{\lambda} \leq \delta\).
    \end{definition}

    Finite refinement therefore decreases the same-unit mesh size from \(\epsilon\) to \(\dfrac{\epsilon}{\lambda}\), while expressing the same refined interval in the finer unit multiplies its numerical value by \(\lambda\).
    For example, a one-minute interval subdivided into 60 equal parts has increments of \(\dfrac{1}{60}\) in the same unit.
    Applying \(S_{60}\) instead expresses the same interval in seconds, giving the numerical value 60 rather than 1.
    In unit-full notation, the numerical action \(S_{60}\) corresponds to multiplication by the conversion factor \(\dfrac{\qty{60}{\second}}{\qty{1}{\minute}}\).
    Thus the same-unit refined mesh \(\dfrac{\qty{1}{\minute}}{60}\) is represented in the finer unit as \(\dfrac{\qty{60}{\second}}{\qty{1}{\minute}} \dfrac{\qty{1}{\minute}}{60} = \qty{1}{\second}\).
    The abstract map \(S_\lambda\) records only the induced change in numerical value.
    
    \begin{definition}[Local Completion of Observer Valuations]
    \label{LocalCompletionOfObserverValuation}
        Assume arbitrary finite refinability as in Definition~\ref{FiniteRefinementAndValuationScaleAction}: if an observer has resolution \(\epsilon>0\), then for every \(\delta>0\) there exists a finite integer \(\lambda\in\mathbb{N}_+\) such that \(\dfrac{\epsilon}{\lambda} \leq \delta\).
        Fix arbitrary endpoint valuations \(a < b\) and let \(I = \left[a,b\right] \subset \mathbb{R}\).
        Let \(V_I \subset I\) denote the union of the valuation images of all finite refinements preserving them, namely
        \begin{equation}
            V_I \coloneqq \bigcup_{\lambda \in \mathbb{N}_+} \widehat{v^{(\lambda)}} P^{(\lambda)}
        \end{equation}
        For every \(\delta > 0\), a sufficiently fine but finite refinement has resolution at most \(\delta\).
        Hence \(V_I\) is dense in \(I\).
        More explicitly, let \(x \in I\) and \(\delta>0\), and choose a finite \(\lambda\in\mathbb{N}_+\) such that \(\dfrac{\epsilon}{\lambda} \leq \delta\).
        If \(x = b\), then \(x \in V_I\), otherwise, there exist consecutive refined valuation points \(v_k\) and \(v_{k+1}\) in \(V_I\) such that \(v_k \leq x < v_{k+1}\) and \(v_{k+1} - v_k = \dfrac{\epsilon}{\lambda}\).
        Therefore, \(0 \leq x-v_k < \delta\), and hence \(V_I\) is dense in \(I\).
        
        We define the local completed valuation domain associated with this refinement formally to be the completion of \(V_I\), canonically identified with \(I\).
        Thus, the continuous domain is obtained by completing the valuation structure generated by the assumed family of arbitrarily fine but finite refinements; it is not a continuum derived from finite discreteness alone.
    \end{definition}

    This construction is local in the following sense.
    No individual observer is assumed to possess a valuation covering the whole real line. 
    Rather, the endpoint valuations \(a < b\) may be chosen arbitrarily \emph{before} the measurement window is fixed, while, after they are fixed, all refinement and completion arguments take place on the compact interval \(I = \left[a,b\right]\).

    \begin{definition}[Projection]
    
        Let $P \subset (X,\geq)$ be an observer with a valuation $v \colon P \to \mathbb{R}$.
        An event $x \in X$ can be projected onto $P$ if there exists an event $p \in P$ such that $p \geq x$.
        Since $P$ is finite and $P$ is totally ordered, there exists a unique least event $p_x \in P$ such that $p_x \geq x$ if $x$ can be projected onto $P$.
        This correspondence $x \mapsto p_x$ defines a projection of an event onto the observer $P$, assigning to $x$ the valuation $v p_x$, where we denote the application of a map to an element by juxtaposition; for example, $v p_x$ denotes the valuation of the projected event $p_x$.
        Due to the partial nature of the order $\geq$, not all events in $X$ can be projected onto a given $P$.

    \end{definition}
    
    \begin{definition}[Synchronization]

        Two observers $P$ and $Q$ can be synchronized if events on $P$ may be projected onto $Q$ and vice versa, i.e., both forward and backward projections, relative to one observer, onto the other observer exist.
        We require the projection maps to preserve the order structure of the chains.
        
    \end{definition}

    \begin{definition}[Interval Pairs]
    \label{IntervalPairs}
        Let $P$ and $Q$ be two synchronized observers; we identify the events on an observer with their fixed valuations.
        Let $x_1, x_0 \in X$ be two events such that $x_1 > x_0$. 
        If two events $x_1$ and $x_0$ can be projected onto both observers, the interval from $x_0$ to $x_1$ is quantified by the pair:
        \begin{equation}
            \left(\Delta p, \Delta q\right)
            \coloneqq
            (p_1-p_0, q_1-q_0),
        \end{equation}
        where $p_0, p_1 \in P$ and $q_0, q_1 \in Q$ are the respective valuations of projected events.
        
    \end{definition}

    Since the projection maps preserve order, if \(x_1 > x_0\), then \(\Delta p, \Delta q \geq 0\).
    Equality may occur when two distinct events \(x_0\) and \(x_1\) project to the same observer event, corresponding to a separation below the resolving power of the finite valuation.
    In what follows we restrict attention to the strictly positive subclass:
    \begin{equation}
        \Delta p, \Delta q > 0,
    \end{equation}
    for which projections onto both observers exist and yield nondegenerate interval valuations.
    Boundary cases with one vanishing component will be discussed separately in Section~\ref{BoundaryStructureAndInvariantSpeedLimit}.

    Having constructed observer-induced interval pairs, we now introduce the principal additional structural postulates of the paper.
    We assume that an interval pair admits a scalar composition law \(\left(\Delta p, \Delta q\right) \mapsto \Delta p \circ \Delta q\).
    The existence of this operation \(\circ\) is \emph{not} derived from the causal order. 
    Rather, the purpose of the following theorem is to determine its form under stated structural and regularity assumptions.

\subsection{A Scalar Composition of Observer Valuations}
    We now specify this scalar composition law on the completed local valuation windows.
    For each compact valuation interval \(I \subset \mathbb{R}_+\), the law is represented by a continuous binary product \(\circ_I\) on \(I\) with compatible realizations on overlapping windows.
    
    \begin{definition}[Scalar-Composition Postulate and Regularity Assumptions]
    \label{ScalarCompositionPostulateAndRegularityAssumptions}
        On each local completed valuation domain \(I \subset \mathbb{R}_+\) of Definition~\ref{LocalCompletionOfObserverValuation}, we postulate a scalar composition:
        \begin{equation}
            \circ_I \colon I \times I \to \mathbb{R}_+.
        \end{equation}
        These local realizations are required to agree wherever their domains overlap:
        \begin{equation}
            \circ_{I_1} = \circ_{I_2} \quad \text{on \(I_1 \cap I_2\)}.
        \end{equation}
       
        Since the endpoint valuations of an observer may be chosen arbitrarily, every finite collection of positive interval valuations appearing in a calculation is contained in some compact interval \(I \subset \mathbb{R}_+\). 
        Compatibility on overlaps therefore allows us to suppress the window label, and write the scalar composition law as:
        \begin{equation}
            \circ \colon \mathbb{R}_+ \times \mathbb{R}_+ \to \mathbb{R}_+,
            \qquad
            (\Delta p,\Delta q) \mapsto \Delta p \circ \Delta q.
        \end{equation}
        We then impose the following regularity conditions:
        \begin{enumerate}
            \item Associativity:

            We restrict attention to scalar compositions that are associative:
            \begin{equation}
                \left(\Delta p \circ \Delta q\right) \circ \Delta r = \Delta p \circ \left(\Delta q \circ \Delta r\right)
            \end{equation}
            for all \(\Delta p, \Delta q, \Delta r > 0\).

            \item Cancellativity:

            For each fixed $\Delta q$, the map $\Delta p \mapsto \Delta p \circ \Delta q$ is injective, and dually, for each fixed $\Delta p$, $\Delta q \mapsto \Delta p \circ \Delta q$ is injective:
            \begin{equation}
                \Delta p \neq \Delta p'
                \implies
                \Delta p \circ \Delta q \neq \Delta p' \circ \Delta q
                \qquad
                \text{and}
                \qquad
                \Delta q \neq \Delta q'
                \implies
                \Delta p \circ \Delta q \neq \Delta p \circ \Delta q'.
            \end{equation}

            \item Continuity:

            The scalar composition is jointly continuous on each local completed valuation domain.
            Because \(\circ_I\) is continuous for each \(I\) and local realizations agree on overlaps, the resulting global law is jointly continuous.
            This is an independent regularity assumption on \(\circ\), not a consequence of the finite-refinement construction of Definition~\ref{LocalCompletionOfObserverValuation}.
            Moreover, since \(I \times I\) is compact, each continuous \(\circ_I\) is uniformly continuous, so every prescribed output tolerance can be controlled by a sufficiently fine but finite refinement.
        \end{enumerate}

        By Acz\'el's General Representation Theorem, see Theorem~\ref{AGRT}, the binary product $\circ$ possesses a continuous bijective generator function $g \colon \mathbb{R}_+ \to J$ such that:
        \begin{equation}
        \label{eqOfAGRP}
            \Delta p \circ \Delta q
            = g^{-1} \left( g \Delta p + g \Delta q\right).
        \end{equation}
        Although it is not assumed a priori, the scalar measure is necessarily commutative under these conditions.
        This induced commutativity corresponds to reciprocity between synchronized observers.
       
        We impose two further assumptions.
        \begin{enumerate}[resume]
            \item Identity Condition:
            \label{IdentityCondition}

            We require \(0 \in J\).
            Equivalently, the scalar composition possesses an identity element \(e \coloneqq g^{-1} 0\), since \( g(e\circ x) = 0 + gx = gx\).
            The form \(0 \in J\) is used in the rigidity proof below.

            \item Scale Covariance:
            \label{scaleCovarianceAssertion}

            Scale covariance expresses that the scalar law is independent of the chosen valuation unit.
            If one observer's numerical interval valuation is rescaled by \(\lambda>0\), then
            \begin{equation}
            \label{eqOfLambdaAction}
                \left(S_\lambda \Delta p \right) \circ \Delta q
                =
                S_\lambda \left(\Delta p \circ \Delta q \right).
            \end{equation}
            This homogeneous scaling behavior expresses the absence of a preferred scale for the observer's clock: measurements expressed with different valuation units must be consistent up to the corresponding overall scaling.
            In particular, the relative comparison of intervals is invariant under such reparametrization.
        
        \end{enumerate}
    \end{definition}
    
    By commutativity,
    \begin{equation}
        \Delta p \circ \left(S_\mu \Delta q\right) = S_\mu (\Delta p \circ \Delta q),
        \qquad \mu > 0,
    \end{equation}
    and hence two-sided scaling will follow:
    \begin{equation}
        \left( S_\lambda \Delta p\right) \circ \left( S_\mu \Delta q\right)
        =
        S_{\lambda\mu} \left(\Delta p \circ \Delta q\right),
        \qquad \lambda, \mu > 0.
    \end{equation}
    Thus, two-sided rescaling follows from commutativity together with the primitive one-sided covariance condition.

    The primitive scaling operation acts on the valuation unit of one observer at a time.
    For synchronized observers, mutual projections permit the corresponding simultaneous rescaling to be defined consistently.
    Hence, one-sided scale covariance is imposed at a primitive level, whereas simultaneous rescaling of both observer valuations is a derived operation.
    
    \begin{theorem}[Logarithmic Rigidity]
    \label{mainTheorem}
        Let \(\circ \colon \mathbb{R}_+ \times \mathbb{R}_+ \to \mathbb{R}_+\) be associative, cancellative, and continuous, and satisfy identity condition and scale covariance assumption of Definition~\ref{ScalarCompositionPostulateAndRegularityAssumptions}.
        Then its Acz\'el generator \(g\) is of the form \(gx = g1 + \alpha \ln x\), where \(\alpha \neq 0\).
    \end{theorem}

    \begin{proof}
        By Acz\'el's General Representation Theorem, the associative, cancellative, and continuous binary product $\circ$ possesses the generator representation shown in \eqref{eqOfAGRP}.

        Let $\lambda > 0$.
        The $\lambda$-action in \eqref{eqOfLambdaAction} yields $g \left(\lambda \Delta p\right) + g \Delta q = g \left(\lambda g^{-1}\left(g \Delta p + g \Delta q\right)\right)$.
        Put
        \begin{equation}
            h_\lambda \colon J \to J, 
            \qquad
            x \mapsto g\left(\lambda g^{-1} x\right).
        \end{equation}
        Introducing $x = g \Delta p$ and $y = g \Delta q$, we have
        \begin{equation}
            \left(h_\lambda x\right) + y = h_{\lambda}(x+y),
        \end{equation}
        which holds for all $x,y \in J$, since the representation identifies $\left(\mathbb{R}_+, \circ\right)$ with $(J,+)$, and the set $J$ is closed under addition.
        Using the identity condition $0 \in J$, we may set $x=0$.
        Then, we find $\left(h_\lambda 0\right) + y = h_\lambda y = g\left(\lambda \Delta q\right)$.
        That is, the $\lambda$-action is additive through $g$:
        \begin{equation}
            g\left(\lambda \Delta q\right) = y + h_\lambda 0 = g\Delta q + h_\lambda 0.
        \end{equation}
        Choosing $\lambda = 1$ yields $h_1 0 = 0$.
        Since $\left(\lambda_2 \lambda_1\right) \Delta q = \lambda_2 \left(\lambda_1 \Delta q \right)$, it follows that $h_{\lambda_2 \lambda_1} 0 = h_{\lambda_2} 0 + h_{\lambda_1} 0$ for any $\lambda_1, \lambda_2 > 0$.
        So, $\lambda \mapsto h_\lambda 0$ is a continuous multiplicative-to-additive homomorphism, namely from $\mathbb{R}_+$ to $\mathbb{R}$, by continuity of $g$.
        Define
        \begin{equation}
            \phi \colon \mathbb{R} \to \mathbb{R},
            \qquad
            s \mapsto 
            h_{\exp s} 0 
            = g\left(\left(\exp s\right) g^{-1} 0\right).
        \end{equation}
        We observe
        \begin{equation}
            \phi \left(s_1 + s_2\right)
            =
            h_{\exp \left(s_1 + s_2\right)} 0
            =
            h_{\exp s_1 \exp s_2} 0
            =
            h_{\exp s_1} 0
            +
            h_{\exp s_2} 0
            =
            \phi s_1
            +
            \phi s_2.
        \end{equation}
        Since $\phi \colon \mathbb{R} \to \mathbb{R}$ is continuous, $\phi$ is linear by Lemma~\ref{CauchyFunctionalEquation}.
        Hence, we have $h_\lambda 0 = \phi \ln \lambda = \alpha \ln \lambda$, where $\alpha$ is a constant.
        Fix a reference interval of unit valuation, denoted by $1 \in \mathbb{R}_+$.
        Then, $\Delta q = \Delta q \cdot 1$ expresses scaling of this reference unit interval, and thus
        \begin{equation}
            g \Delta q = g \left( \Delta q \cdot 1 \right) = g1 + h_{\Delta q} 0 = g1 + \alpha \ln \Delta q.
        \end{equation}
        Since $g$ is bijective, the linear coefficient $\alpha$ must be nonzero, otherwise $g$ would be a constant.
    \end{proof}

    The inverse $g^{-1}$ is given by $g^{-1} x = \exp \left( \dfrac{x - g1}{\alpha} \right)$.
    The corresponding scalar measure is thus:
    \begin{equation}
    \label{eqOfEssentialNaturalLogarithm}
        \Delta p \circ \Delta q
        =
        \kappa \Delta p \Delta q,
    \end{equation}
    where \(\kappa \coloneqq \exp\dfrac{g1}{\alpha} > 0\).

\subsection{Boundary Structure and Invariant-Speed Interpretation}
\label{BoundaryStructureAndInvariantSpeedLimit}

    Let $P$ and $Q$ denote two synchronized observers.
    Consider observer-exchange, \(\tau \left(\Delta p, \Delta q\right) \coloneqq \left(\Delta q, \Delta p\right)\).
    Since \(\tau\) is an involution, \(\tau^2 = \mathrm{id}\), its eigenvalues are \(\pm 1\).
    The canonical projections to the eigenspaces are
    \begin{equation}
    \label{eqOfProjections}
        \tau_\pm = \frac{1}{2} \left( \mathrm{id} \pm \tau \right),
    \end{equation}
    where \((+)\)-sign corresponds to the symmetric and \((-)\)-sign the antisymmetric directions, respectively.
    Hence, for a valuation \(\left(\Delta p, \Delta q\right)\), the corresponding eigendecompositions are
    \begin{equation}
    \label{eqOfEigenDecompositions}
        \tau_+ \left(\Delta p, \Delta q\right)
        =
        \frac{\Delta p + \Delta q}{2} \left(1,+1\right)
        ,
        \qquad
        \tau_- \left(\Delta p, \Delta q\right)
        =
        \frac{\Delta p - \Delta q}{2} \left(1,-1\right).
    \end{equation}
    
    \begin{definition}[Temporal and Spatial Intervals]
    \label{TemporalAndSpatialIntervals}
        As stated in Definition~\ref{Observers} and Definition~\ref{ValuationAndResolution}, $\Delta p$ is the local time of the observer $P$. 
        We define the temporal interval $\Delta t$ and the spatial interval $\Delta x$ by
        \begin{equation}
            \Delta t \coloneqq \frac{\Delta p + \Delta q}{2}, 
            \qquad
            \Delta x \coloneqq \frac{\Delta p - \Delta q}{2},
        \end{equation}
        where \(\Delta t\) is invariant under exchange of the two observers, whereas \(\Delta x\) changes its sign.
        Thus \(\Delta x\) behaves as an oriented spatial component rather than as a scalar norm.
        This suggests an underlying connection between observer exchange and reversal of spatial orientation.
        The temporal and spatial coordinates are therefore the coefficients of the symmetric and antisymmetric eigendirections of the natural observer-exchange involution as in \eqref{eqOfEigenDecompositions}.
            
        Its inversion yields $\Delta p = \Delta t + \Delta x$ and $\Delta q = \Delta t - \Delta x$.
        In particular, $\Delta t$ represents the arithmetic mean of the valuations assigned by the two observers, capturing their common, i.e., symmetric, temporal component.
        Within the $k$-calculus context, the antisymmetric difference $\Delta p - \Delta q$ supplies an oriented spatial component; its magnitude corresponds to twice the associated scalar separation.
    \end{definition}    
    
    Relative to observer $P$, we define the ratio $\beta$ between spatial and temporal intervals:
    \begin{equation}
    \label{eqOfSpeedOfQRelativeToP}
        \beta 
        \coloneqq \frac{\Delta x}{\Delta t} 
        = \frac{\Delta p - \Delta q}{\Delta p + \Delta q}.
    \end{equation}
    We have several immediate consequences.
    First, \(\beta\) is bounded.
    Since both \(\Delta p > 0\) and \(\Delta q > 0\), we have \(\left| \Delta p - \Delta q \right| < \Delta p + \Delta q\), and therefore \(\left|\beta\right| < 1\).
    Second, the two boundary branches depend only on the ratio of the observer valuations:
    \begin{equation}
        \beta \dashrightarrow +1 \iff \frac{\Delta q}{\Delta p} \dashrightarrow 0^+,
        \qquad
        \beta \dashrightarrow -1 \iff \frac{\Delta p}{\Delta q} \dashrightarrow 0^+.
    \end{equation}
    Thus one observer interval becomes negligible relative to the other.
    At fixed positive valuation unit, this limiting ratio may equivalently be approached by an unbounded number of ticks on the other observer.
    Moreover, since every observer contains only finitely many ticks, the limiting ratio \(\left|\beta\right| \dashrightarrow 1\) is not realized by an interior positive interval pair.
    It represents a boundary configuration of the finite two-observer protocol.

\subsection{Invariance under $\lambda$-action}

    For every fixed \(\lambda>0\), since \(S_\lambda \Delta q = \lambda \Delta q\),
    \begin{equation}
        S_\lambda \Delta q \dashrightarrow 0^+
        \iff
        \Delta q \dashrightarrow 0^+.
    \end{equation}
    Hence, the boundary of the positive interval-pair domain is preserved by the valuation-scale action.

    Using commutativity together with the one-sided covariance relation \eqref{eqOfLambdaAction},
    \begin{equation}
    \label{eqOfLambdaAction'}
        \Delta p \circ \left( S_\lambda \Delta q \right)
        =
        S_\lambda (\Delta p \circ \Delta q),
        \qquad
        \lambda > 0.
    \end{equation}
    Using \eqref{eqOfEssentialNaturalLogarithm} together with the covariance relation \eqref{eqOfLambdaAction'}, as \(\Delta q \dashrightarrow 0^+\),
    \begin{equation}
        \Delta p \circ \lambda \Delta q = \lambda \kappa \Delta p \Delta q \dashrightarrow 0^+, 
    \end{equation}
    for any $\lambda>0$.
    Since \(\left|\beta\right|=1\) occurs on the two boundary branches, \(\Delta q = 0\) and \(\Delta p = 0\), both branches are preserved by positive valuation rescaling.

\subsection{Lorentzian Quadratic Form}

    The scalar measure determined by the composition law admits a canonical quadratic representation under symmetric/antisymmetric decomposition defined in Definition~\ref{TemporalAndSpatialIntervals} of observer valuations.

    \begin{theorem}[Induced Lorentzian Quadratic Form]

        Let $\circ$ be the binary product in Theorem~\ref{mainTheorem}, so that $\Delta p \circ \Delta q = \kappa \Delta p \Delta q$, where $\kappa > 0$.
        Using the temporal interval $\Delta t$ and spatial interval $\Delta x$ in Definition~\ref{TemporalAndSpatialIntervals}, we have
        \begin{equation}
        \label{eqOfMinkowskiUpToScale}
            \Delta p \circ \Delta q = \kappa \left(\left(\Delta t\right)^2 - \left(\Delta x \right)^2\right).
        \end{equation}
        The decomposition into symmetric and antisymmetric directions is canonically determined by the \((+1)\) and \((-1)\) eigenspaces of the observer-exchange involution.
        With the projection normalization in \eqref{eqOfProjections}, the temporal \(\Delta t\) and spatial \(\Delta x\) coordinates are fixed as in Definition~\ref{TemporalAndSpatialIntervals}.
    \end{theorem}

    We use \emph{timespace} to emphasize the convention selected here, in which the observer-exchange symmetric temporal coordinate carries the positive sign.

    \begin{proof}
        A direct algebraic calculation under the linear change of variables yields
        \begin{equation}
            \Delta p \Delta q = \left(\frac{\Delta p + \Delta q}{2} \right)^2 - \left(\frac{\Delta p - \Delta q}{2} \right)^2 = \left(\Delta t\right)^2 - \left(\Delta x\right)^2.
        \end{equation}
        This identity follows solely from the linear transformation $\left(\Delta p, \Delta q\right) \mapsto \left(\Delta t, \Delta x\right)$.
        Substituting into $\Delta p \circ \Delta q = \kappa \Delta p \Delta q$, we obtain the stated form.
        Since the multiplicative form of $\circ$ is uniquely determined, up to scale, by Theorem~\ref{mainTheorem}, this quadratic form is likewise unique up to an overall multiplicative constant.
    \end{proof}

    The constant factor \(\kappa = \exp \dfrac{g1}{\alpha} > 0\) in \eqref{eqOfMinkowskiUpToScale} can be absorbed into a choice of unit.
    
    \begin{definition}[Normalized Scalar Measure]
        Let $P$ and $Q$ be two synchronized observers.
        We have shown \(\Delta p \circ \Delta q = \kappa \Delta p \Delta q\), where \(\kappa > 0\).
        Selecting the calibration convention \(1 \circ 1 = 1\) fixes \(\kappa = 1\), equivalently \(g1 = 0\), and yields the normalized scalar measure \(\Delta p \circ \Delta q = \Delta p \Delta q\).
        This generator therefore takes the form \(g = \alpha \ln\) with \(\alpha \neq 0\), representing the remaining multiplicative freedom in the choice of generator.
        In this normalization, the normalized scalar measure coincides with the standard \((1+1)\)-dimensional Lorentzian quadratic form, with the convention that the temporal component carries the positive sign.

    \end{definition}    

    The one-dimensionality of the temporal coordinate in the present construction is a consequence of the observer model: each observer is a finite chain equipped with a scalar order-preserving clock valuation, and its refinement completion is therefore a real interval. 
    Thus the single temporal coordinate \(\Delta t\) is intrinsic to the observer-as-chain model.
    This is not intended as a derivation that physical time must have one dimension. 
    By contrast, the observer-exchange antisymmetric sector supplies only a single signed spatial component \(\Delta x\), with no structure from which additional spatial directions can be reconstructed. 
    Consequently, the present formalism does not determine spatial dimensionality.

\section{Conclusion}
    We model the underlying causal structure as a partially ordered set observed through finite chains.
    Every observer and every refinement remains finite, while arbitrarily fine finite refinements give controlled approximation on compact valuation windows.
    The continuous scalar law is imposed separately on the corresponding completed valuation domain.
    Within this framework, any scalar interval composition satisfying associativity, cancellativity, and continuity admits an additive Acz\'el generator. 
    The identity condition and one-sided scale covariance then force \(gx = g1 + \alpha \ln x, \alpha \neq 0\), and hence \(\Delta p \circ \Delta q = \kappa \Delta p \Delta q, \kappa > 0\).
    The observer-exchange involution canonically decomposes interval pairs into symmetric and antisymmetric components: \(\Delta p = \Delta t + \Delta x, \Delta q = \Delta t - \Delta x\).
    Substitution into the multiplicative law gives \(\Delta p \circ \Delta q = \kappa \Delta p \Delta q = \kappa \left((\Delta t)^2 - (\Delta x)^2\right)\), and calibration \(1 \circ 1 = 1\) fixes \(\kappa = 1\), yielding the normalized Lorentzian quadratic form:
    \begin{equation}
        \Delta p \circ \Delta q = (\Delta t)^2 - (\Delta x)^2.
    \end{equation}
    The same construction identifies \(\left|\beta\right| = 1\) as the boundary of the positive interval-pair domain, with \(\left|\beta\right| < 1\) in its interior.
    This boundary is invariant under the positive-real valuation-scale action and independent of the scalar normalization.
    Its interpretation as an invariant speed bound belongs to the standard \(k\)-calculus reading of \(\beta\), rather than to the algebraic rigidity theorem itself.
    Thus, the Lorentzian quadratic form is not claimed to follow from causal order alone.
    The result is a conditional rigidity theorem in which causal order supplies the observer framework, the stated scalar-composition, regularity, identity, and scale covariance assumptions determine the multiplicative law, while observer exchange fixes the symmetric and antisymmetric directions whose factorization produces the Lorentzian signature.
    
\section*{Acknowledgments}
    The author would like to acknowledge the assistance of ChatGPT (OpenAI) and Gemini (Google) in the refinement of the manuscript's tone and the technical editing of the LaTeX formatting.

\appendix
\section{Analytical Foundations}
    We record an elementary \(\epsilon>0\) criterion for non-strict inequalities that is used repeatedly in Appendix~\ref{appendixAGRT}.

    \begin{lemma}[Characterization of Real Inequality]
    \label{epsilonZeroLemma}
        For two real numbers $a,b \in \mathbb{R}$, $a \leq b$ iff for each positive $\epsilon > 0$, $a < b+\epsilon$, while for a real number $z \in \mathbb{R}$, $z = 0$ is characterized by the bound $\left|z\right|< \epsilon$ for each positive $\epsilon > 0$.

        \begin{proof}
            It suffices to show the first case.
            If $a \leq b$, then for each positive $\epsilon>0$, $a \leq b + 0 < b + \epsilon$.
            Conversely, if $a > b$, define $\epsilon \coloneqq \dfrac{a-b}{2}$. 
            Then $a-(b+\epsilon) = a-b - \dfrac{a-b}{2} = \dfrac{a-b}{2} > 0$.
            So $a \not < b+\epsilon$.
        \end{proof}
    \end{lemma}
    
\section{Cauchy's Additive Functional Equation}

    Cauchy's additive functional equation is classical in the theory of functional equations. 
    Here we record the standard fact that continuity at one point forces an additive map from \(\mathbb{R}\) to \(\mathbb{R}\) to be linear.
    
    \begin{lemma}[Cauchy's Additive Functional Equation]
    \label{CauchyFunctionalEquation}
        Let $\phi\colon \mathbb{R} \to \mathbb{R}$ be additive, i.e., $\phi(x+y) = \phi x + \phi y$ for any $x,y \in \mathbb{R}$, and continuous at a point.
        Then $\phi$ is a linear function.
    \end{lemma}

    \begin{proof}
        Since $\phi$ is additive, $\phi$ is finitely additive.
        Since $\phi 0 = \phi (0+0) = \phi 0 + \phi 0$, we obtain $\phi 0 = 0$.
        Moreover, $\phi$ is an odd function, since $0 = \phi 0 = \phi\left(x+ (-x)\right) = \phi x + \phi (-x)$.
        Let $\alpha \coloneqq \phi 1$.
        We will show that $\phi x = \alpha x$ for each $x \in \mathbb{R}$.

        \begin{itemize}
            \item For each positive integer $n \in \mathbb{N}$, $\phi n = \alpha n$.

                Let $n \in \mathbb{N}$ and suppose $\phi n = \alpha n$.
                Then $\phi(n+1) = \phi n + \phi 1 = \alpha n + \alpha = \alpha(n+1)$.
                Recalling $\phi 0 = 0$, by mathematical induction, we conclude $\phi$ is linear on $\mathbb{N}$.

            \item For each integer $n \in \mathbb{Z}$, $\phi n = \alpha n$.
            
                Let $-n$ be a negative integer, $n \in \mathbb{N}$.
                Since $\phi$ is an odd function, $\phi(-n) = - \phi n = - \alpha n = \alpha (-n)$.

            \item Toward $\mathbb{Q}$.

                For a rational number $\dfrac{p}{q} \in \mathbb{Q}$, given by two integers $p,q$ with $q>0$, since $\phi$ is finitely additive, we have
                \begin{equation}
                    q \phi\frac{p}{q}    
                    =
                    \underbrace{\phi\frac{p}{q} + \cdots + \phi\frac{p}{q}}_{\text{$q$ terms}}    
                    =
                    \phi\left( \underbrace{\frac{p}{q} + \cdots + \frac{p}{q}}_{\text{$q$ terms}} \right)
                    =
                    \phi p
                    =
                    \alpha p.
                \end{equation}
                If $\dfrac{p}{q} = \dfrac{p'}{q'}$ is another representative with $q'>0$, we also have $q' \phi \dfrac{p'}{q'} = \alpha p'$.
                Therefore, $\phi r = \alpha r$ for each $r \in \mathbb{Q}$.
                
        \end{itemize}

        Since $\mathbb{Q}$ is dense in $\mathbb{R}$, the one-point continuity assumption ensures that $\phi x = \alpha x$ for each $x \in \mathbb{R}$.
        Indeed, if we suppose $\phi$ is continuous at $z \in \mathbb{R}$.
        Let $x \in \mathbb{R}$ and $\left\{r_n \in \mathbb{Q} \mid n \in \mathbb{N} \right\}$ be a convergence sequence: $r_n \dashrightarrow x$ as $n \dashrightarrow \infty$.
        Then $z + r_n - x \dashrightarrow z$ as $n \dashrightarrow \infty$ and $\lim_{n\to\infty}\phi\left(z + r_n -x \right) = \phi z$, where the left-hand side is
        \begin{equation}
            \lim_{n\to\infty}\phi\left(z + r_n -x \right)
            =
            \lim_{n\to\infty}\left(\phi z + \phi r_n - \phi x \right)
            =
            \phi z + \lim_{n\to\infty}\phi r_n - \phi x.
        \end{equation}
        But, as \(n \dashrightarrow \infty\), \(\phi r_n = \alpha r_n \dashrightarrow \alpha x\). 
        Hence, \(\phi x = \alpha x\).
    \end{proof}

\section{Acz\'el's General Representation Theorem for Binary Products}
\label{appendixAGRT}
    Here, we provide the detailed proof of the additive-generator \(g\) representation for an associative, cancellative, and continuous binary product \(\circ\), following Craigen and P{\'a}les~\cite{craigen1989associativity}.
    The result established in this appendix yields
    \begin{equation}
        g(x\circ y) = gx + gy.
    \end{equation}
    The logarithmic specialization of the generator \(g\) is \emph{not} a consequence of these hypotheses alone; it is obtained in Theorem~\ref{mainTheorem} after imposing the additional identity and scale covariance assumptions of Definition~\ref{ScalarCompositionPostulateAndRegularityAssumptions}. 
    We include the proof here to make explicit the functional-equation input used in the main theorem.

    Throughout this section, we assume that $I$ is a real interval with at least two elements.
    
    \begin{definition}[Associative Binary Product]
        We consider an associative binary product $\circ \colon I\times I \to I$, namely $(s \circ t) \circ u = s \circ (t \circ u)$ for any $s,t,u \in I$. 
        We further assume the following conditions:
        \begin{description}
            \item[Cancellativity]
            The binary product $\circ$ is cancellative from both sides:
            \begin{itemize}
                \item If $s \circ t = s' \circ t$ holds, then $s = s'$.
                
                \item If $s \circ t = s \circ t'$ holds, then $t = t'$.

            \end{itemize}

            \item[Continuity]
            The binary product $\circ$ is continuous with respect to the subspace topology $I \subset \mathbb{R}$.
        \end{description}
    \end{definition}

    \begin{lemma}
    \label{preliminaryLemma}
        Let \(I, J \subset \mathbb{R}\) be intervals and \(f \colon I \to J\) be continuous and injective.
        Then \(f\) is strictly monotone.
    \end{lemma}

    \begin{proof}
        Let \(a<b<c\) in \(I\).
        Since \(f\) is injective, \(fa, fb, fc\) are all distinct.
        If \(fb\) were greater than both \(fa\) and \(fc\), we could select \(r\) such that \(\max\{fa,fc\} < r < fb\).
        By the intermediate value theorem, there would be \(a < u < b\) and \(b < v < c\) such that \(fu = r = fv\), contradicting injectivity.
        Similarly, \(fb\) cannot be smaller than both of \(fa\) and \(fc\).
        Hence, \(fb\) always lies between \(fa\) and \(fc\).
        Fixing one pair \(a<b\), this property shows that \(f\) is strictly increasing if \(fa < fb\), and strictly decreasing if \(fa > fb\).
    \end{proof}

    \begin{definition}[Idempotents]
        An element $e \in I$ is called an idempotent relative to $\circ$ iff $e \circ e = e$.
        
    \end{definition}
    
    \begin{lemma}
        There is at most one idempotent in $I$.
    \end{lemma}

    \begin{proof}
        Suppose $d\circ d = d$ and $e \circ e = e$.
        Applying $e$ from the right, we have $(d\circ d) \circ e = d\circ (d \circ e) = d \circ e$.
        Since $\circ$ is cancellative, we obtain $d\circ e = e$.
        Dually, $d \circ e \circ e = d \circ e$ implies $d\circ e = d$.
    \end{proof}

    \begin{remark}
        Since the interval $I$ cannot have two distinct idempotents, we can fix an element $c \in I$ with $c \circ c \neq c$.
        We denote $c \circ c \gtrless c$ to trace the case-by-case scenarios:
        \begin{equation}
            a \gtrless b 
            :\iff 
            \begin{cases}
                a > b, & c \circ c > c \\     
                a < b, & c \circ c < c     
            \end{cases}
            \qquad
            a \lessgtr b 
            :\iff 
            \begin{cases}
                a < b, & c \circ c > c \\     
                a > b, & c \circ c < c     
            \end{cases}               
        \end{equation}
        and similarly,
        \begin{equation}
            a \gtreqless b 
            :\iff 
            \begin{cases}
                a \geq b, & c \circ c > c \\     
                a \leq b, & c \circ c < c     
            \end{cases}
            \qquad
            a \lesseqgtr b 
            :\iff 
            \begin{cases}
                a \leq b, & c \circ c > c \\     
                a \geq b, & c \circ c < c.     
            \end{cases}               
        \end{equation}
    \end{remark}

    \begin{lemma}[Order Preserving Canceling Laws]
    \label{lemma1}
        Let $x,y \in I$.
        The following are equivalent:
        \begin{itemize}
            \item $y>x$,
            \item for all \(z \in I\), \(z \circ y > z \circ x\),
            \item for all \(z \in I\), \(y \circ z > x \circ z\).
        \end{itemize}
    \end{lemma}

    \begin{proof}
        It suffices to show the equivalence of the first two statements; the third follows symmetrically.
        
        For each $z \in I$, let $f_z \colon I \to I; x \mapsto z \circ x$.
        Let $x,y \in I$ and suppose $y>x$.
        Then, for each $z \in I$, $f_z y \neq f_z x$, otherwise, by cancellation, we would have $y = x$.
        Thus, given $y>x$, since $I \subset \mathbb{R}$ is totally ordered, either $f_z y > f_z x$ or $f_z y < f_z x$ is true for each $z \in I$.
        For fixed $y>x$, define the sign map:
        \begin{equation}
            \sigma_{y>x} \colon I \to \{-1,+1\},
            \qquad
            z \mapsto 
            \begin{cases}
                +1, & f_z y > f_z x \\
                -1, & f_z y < f_z x. 
            \end{cases}
        \end{equation}
        If we consider a map $z \mapsto f_z y - f_z x$, it is continuous and never zero, hence its sign, namely $\sigma_{y>x}$, is locally constant.
        Since the interval $I$ is connected and the sign $\sigma_{y>x}$ is locally constant with values in a discrete set, it follows that $\sigma_{y>x}$ is constant.
        Suppose, for contradiction, that there exists $w \in I$ such that $f_w y < f_w x$.
        By Lemma~\ref{preliminaryLemma}, \(f_w\) is strictly monotone; since \(x<y\) but \(f_w x > f_w y\), \(f_w\) is strictly decreasing.
        Since $f_w$ is order-reversing, applying $f_w$ both sides yields $f_w \left(f_w y\right) > f_w \left(f_w x\right)$, where, by associativity, 
        \begin{equation}
            f_w \left(f_w x\right) 
            = w \circ \left( w \circ x \right)
            = \left( w \circ w \right)\circ x
            = f_{w\circ w} \; x.
        \end{equation}
        Thus $f_{w\circ w} = f_w \circ f_w$, where the right-hand side is the functional composition of $f_w$ and $f_w$ itself.
        Since $f_{w}$ is order-reversing, the composition $f_{w} \circ f_{w}$ is order-preserving.
        Hence, $f_{w\circ w}$ is order-preserving, so $\sigma_{y>x} \left(w\circ w\right) = +1$.
        Since $\sigma_{y>x}$ is constant, so $\sigma_{y>x} z = \sigma_{y>x} (w\circ w) = +1$ for every element $z \in I$, but $\sigma_{y>x} w = -1$, a contradiction.

        Conversely, assume \(\lnot (y > x)\) i.e., \(y \leq x\).
        If $y = x$, then $z \circ y = z \circ x$ follows; if $y < x$, the result follows by applying the above argument with $x$ and $y$ interchanged: \(z \circ y < z \circ x\) for all \(z \in I\).
    \end{proof}

    \begin{lemma}[Monotone Sequences]
    \label{lemma2}
        Let $x \in I$.
        Then $c \circ x \gtrless x$ and $x \circ c \gtrless x$.
        Thus, if we define, recursively, $x_0 \coloneqq x$ and $x_{n+1} \coloneqq x_{n} \circ c$, i.e., $x_n = x \circ c \underbrace{\circ \cdots \circ}_{n-1} c$ for $n \in \mathbb{N}_+$, the sequence $\left\{x_n \in I \mid n \in \mathbb{N}\right\}$ is increasing/decreasing but its limit is not in $I$.
        That is, $I$ is open from above/below.
    \end{lemma}

    \begin{proof}
        Since $c \circ c \gtrless c$, by Lemma~\ref{lemma1}, $c \circ c \circ x \gtrless c \circ x$.
        This is equivalent to $c \circ x \gtrless x$; similarly, we obtain $x \circ c \circ c \gtrless x \circ c$ and, hence, $x \circ c \gtrless x$.
        \begin{description}
            \item[Initial Condition]
            We have $x_0 = x \lessgtr x \circ c = x_1$.

            \item[Induction Step]
            If $x_n \lessgtr x_{n+1} = x_n \circ c$, applying $c$ both sides, we obtain $x_{n+1} = x_n \circ c \lessgtr x_{n+1} \circ c = x_{n+2}$.
                
        \end{description}
        Hence, $\left\{x_n \in I \mid n \in \mathbb{N}\right\}$ is increasing/decreasing.
        Let $l \coloneqq \lim_{n\to\infty}x_n$, where we consider the extended real $\mathbb{R}\cup \{-\infty,+\infty\}$ so that every monotone sequence has a limit.
        Suppose, for contradiction, that $l \in I$.
        Since $\circ$ is continuous, we would have
        \begin{equation}
            l \circ c 
            = \left(\lim_{n\to\infty} x_n\right) \circ c
            = \lim_{n\to\infty} \left( x_n \circ c \right)
            = \lim_{n\to\infty} x_{n+1}
            = l
        \end{equation}
        but as shown above, if $l \in I$, $l \circ c \gtrless l$ must be the case, a contradiction.
        Hence, $l \notin I$.

        Since \(I\) is an interval containing every \(x_n\) but \(l \notin I\), the monotone limit \(l\) is the corresponding upper/lower endpoint of \(I\).
        Let $l'$ be an arbitrary upper/lower bound of $I$.
        For each $n \in \mathbb{N}$, $x_n \lessgtr l'$ holds. 
        Hence, $l = \lim_{n\to\infty} x_n \lesseqgtr l'$.
        That is, $l$ is the (least upper bound)/(greatest lower bound) of $I$.
    \end{proof}

    \begin{remark}
        If we set $x = c$, we have an increasing/decreasing sequence $\left\{c^n \mid n \in \mathbb{N}_+ \right\}$ such that
        \begin{equation}
            c^n \dashrightarrow 
            \begin{cases}
                \sup I,& c\circ c > c \\
                \inf I,& c\circ c < c
            \end{cases}
        \end{equation}
        as $n \dashrightarrow \infty$.
    \end{remark}

    \begin{lemma}
    \label{lemma3}
        Let $x \in I$ and $m,n \in \mathbb{N}_+$.
        \begin{itemize}
            \item $c^m > x \circ c^n$ iff $c^m > c^n \circ x$
            \item $c^m = x \circ c^n$ iff $c^m = c^n \circ x$
            \item $c^m < x \circ c^n$ iff $c^m < c^n \circ x$
        \end{itemize}
        where $c^m \coloneqq c \underbrace{\circ \cdots \circ}_{m-1} c$.
    \end{lemma}
        
    \begin{proof}
        Recalling $c^m \circ c^n = c^{m+n} = c^n \circ c^m$, if we apply Lemma~\ref{lemma1} twice, we have
        \begin{equation}
            c^m > x \circ c^n
            \quad\iff\quad
            c^{m+n} > c^n \circ x \circ c^n
            \quad\iff\quad
            c^m > c^n \circ x.
        \end{equation}
        If we replace $>$ by $=$ or $<$, we obtain the desired results.
    \end{proof}

    \begin{lemma}
    \label{lemma4}
        Let $x,y \in I$ and $m,n,i,j \in \mathbb{N}_+$.
        \begin{itemize}
            \item 
            If $c^m > x \circ c^n$ and $c^i > y \circ c^j$, then $c^{m+i} > x \circ y \circ c^{n+j}$ holds.
            Furthermore, $c^m > x \circ c^n$ iff $c^{mk} > x^k \circ c^{nk}$ for all $k \in \mathbb{N}_+$.
         
            \item 
            If $c^m = x \circ c^n$ and $c^i = y \circ c^j$, then $c^{m+i} = x \circ y \circ c^{n+j}$ holds.
            Furthermore, $c^m = x \circ c^n$ iff $c^{mk} = x^k \circ c^{nk}$ for all $k \in \mathbb{N}_+$.
            
            \item 
            If $c^m < x \circ c^n$ and $c^i < y \circ c^j$, then $c^{m+i} < x \circ y \circ c^{n+j}$ holds.
            Furthermore, $c^m < x \circ c^n$ iff $c^{mk} < x^k \circ c^{nk}$ for all $k \in \mathbb{N}_+$.
        \end{itemize}
    \end{lemma}

    \begin{proof}
        It suffices to show the first case.
        Suppose $c^m > x \circ c^n$ and $c^i > y \circ c^j$.
        By Lemma~\ref{lemma3}, we have $c^m > c^n \circ x$. 
        Applying Lemma~\ref{lemma1}, we have that
        \begin{equation}
            c^{m+i} = c^m \circ c^i > c^n \circ x \circ c^i > c^n \circ x \circ y \circ c^j.
        \end{equation}
        Applying Lemma~\ref{lemma3} again, we conclude $c^{m+i} > x \circ y \circ c^{j} \circ c^{n} = x \circ y \circ c^{n+j}$.
        Hence, we have $c^{m+m} > x \circ x \circ c^{n+n}$, namely $c^{2m} > x^2 \circ c^{2n}$.
        Inductively, $c^{3m} > x^3 \circ c^{3n}, \ldots, c^{km} > x^k \circ c^{kn}, \ldots$ as we desire.
    \end{proof}
    
    \begin{lemma}
    \label{rationalsLemma}
        Let $r,r'$ be two rational numbers.
        We can always write $r = \dfrac{m-n}{k}$ and $r' = \dfrac{m'-n}{k}$, where $m,n,k,m' \in \mathbb{N}_+$.
    \end{lemma}

    \begin{proof}
        Let $r = \dfrac{p}{q}$ and $r' = \dfrac{p'}{q'}$ be two representatives, where $p,p' \in \mathbb{Z}$ and $q,q' \in \mathbb{N}_+$.
        Define $k \coloneqq qq'$.
        Then $r = \dfrac{pq'}{k}$ and $r' = \dfrac{p'q}{k}$.
        We can select $n \in \mathbb{N}_+$ sufficiently large so that $pq'+n \geq 1$ and $p'q+n \geq 1$:
        \begin{equation}
            r = \frac{pq'+n - n}{k} = \frac{m-n}{k}
            ,\qquad 
            r' = \frac{p'q+n - n}{k} = \frac{m'-n}{k},
        \end{equation}
        where $m \coloneqq pq'+n$ and $m' \coloneqq p'q+n$.
    \end{proof}
    
    \begin{lemma}
    \label{lemma5}
        Let $x, y \in I$ and suppose $x\circ y \leq y \circ x$.
        Then, $x^n \circ y^n \leq (x\circ y)^n \leq y^n \circ x^n$ for each $n \in \mathbb{N}_+$.
    \end{lemma}

    \begin{proof}
        Consider a word of a finite sequence of ``alphabets'' $\left\{x,y\right\}$ combined with the associative binary product $\circ$.
        Thanks to Lemma~\ref{lemma1}, if we replace $y\circ x$ by $x \circ y$, the value of $W$ never increases.
        If we apply this logic to the given word $(x \circ y)^n = x\circ y \circ \cdots \circ x\circ y$, we obtain $x^n \circ y^n \leq (x \circ y)^n$.
        Dually, we can show the other inequality.
    \end{proof}

    \begin{definition}
        Let $x \in I$.
        Let $m,n,k \in \mathbb{N}_+$, and suppose $c^m \gtrless x^k \circ c^n$.
        Such a triple determines a rational number $r \coloneqq \dfrac{m-n}{k}$.
        If $\dfrac{m'-n'}{k'} = \dfrac{m-n}{k}$ is another representation, then we have
        \begin{equation}
            mk' +n'k = m'k + nk'.
        \end{equation}
        By Lemma~\ref{lemma4} and Lemma~\ref{lemma1}, we have
        \begin{align}
        \begin{aligned}
            c^{m} \gtrless x^{k} \circ c^{n} 
            & \iff c^{mk'} \gtrless x^{kk'} \circ c^{nk'} \\
            & \iff c^{mk'+n'k} = c^{mk'} \circ c^{n'k} \gtrless x^{kk'} \circ c^{nk'} \circ c^{n'k} = x^{kk'} \circ c^{nk'+n'k} \\
            & \iff c^{m'k} \circ c^{nk'} = c^{m'k+nk} \gtrless x^{k'k} \circ c^{n'k+nk'} = x^{k'k} \circ c^{n'k} \circ c^{nk'} \\
            & \iff c^{m'k} \gtrless x^{k'k} \circ c^{n'k} \\
            & \iff c^{m'} \gtrless x^{k'} \circ c^{n'}.
        \end{aligned}
        \end{align}
        Hence, 
        \begin{equation}
            r \in S_x \iff
            c^m \gtrless x^k \circ c^n
        \end{equation}
        defines a set of all rational numbers of the form $r = \dfrac{m-n}{k}$ such that $c^m \gtrless x^k \circ c^n$.

        \begin{remark}
        \label{remarkOnExponent}
            By Lemma~\ref{lemma1}, we can formally state that $\dfrac{m-n}{k} \in S_x$ iff $c^m \gtrless x^k \circ c^n$ iff $c^{m-n} \gtrless x^k$, where $m-n$ can be negative integer.
            Furthermore, by Lemma~\ref{lemma4}, $\dfrac{m-n}{k} \in S_x$ iff, formally, $c^r \gtrless x$, where the exponent $r = \dfrac{m-n}{k}$ is now a rational number.
        \end{remark}
       
    \end{definition}

    \begin{lemma}
    \label{SxIsPreciselyTheSetOfRationalsGreater/SmallerThanSomeReal}
        Let $x \in I$ and consider $S_x$:
        \begin{equation}
            S_x
            \coloneqq
            \left\{ \frac{m-n}{k} \;\middle|\; m,n,k \in \mathbb{N}_+: c^m \gtrless x^k \circ c^n \right\}.
        \end{equation}
        Then, $S_x$ is a non-empty subset of $\mathbb{Q}$ and bounded below.
    \end{lemma}

    \begin{proof}
        As shown in Lemma~\ref{lemma2}, $\left\{c^n \mid n \in \mathbb{N}_+\right\}$ is an increasing/decreasing sequence such that $\lim_{n\to\infty}c^n \notin I$.
        Given $x_1 = x \circ c \in I$, since $\left\{c^n \mid n \in \mathbb{N}_+\right\}$ eventually becomes larger/smaller than $x \circ c$, there is some $m \in \mathbb{N}_+$ such that $c^m \gtreqless x\circ c$.
        Since $c^{m+1} \gtrless c^m$, we conclude $\dfrac{(m+1)-1}{1} = m \in S_x$.
        Therefore $S_x \neq \emptyset$.
    
        As shown in Lemma~\ref{lemma2}, $\left\{x_n \mid n \in \mathbb{N}\right\}$ is an increasing/decreasing sequence such that $\lim_{n\to\infty} x_n \notin I$.
        Hence, there is some $n \in \mathbb{N}$ such that $c \lesseqgtr x_n \lessgtr x_{n+1} \lessgtr \cdots$.
        That is $c \lessgtr x \circ c^{n+1}$, i.e., $\dfrac{1-(n+1)}{1} = -n \notin S_x$.
        Thus, there exists $r \in \mathbb{Q}-S_x$. 
        Let this $r$ be written as $r = \dfrac{m-n}{k}$.
        Then $c^m \lesseqgtr x^k \circ c^n$ holds.
        If $r' \in \mathbb{Q}$ satisfies $r' \leq r$, by Lemma~\ref{rationalsLemma}, we may let $r' = \dfrac{m'-n}{k}$ with $m' \leq m$.
        We conclude $r' \notin S_x$ since $c^{m'} \lesseqgtr c^m$:
        \begin{equation}
            c^{m'} \lesseqgtr c^m \lesseqgtr x^k \circ c^n.
        \end{equation}
        Thus, all rational numbers no greater than $r$ lie outside $S_x$. 
        Hence $r$ is a lower bound.
    \end{proof}

    \begin{definition}[Generator Function]
    \label{GeneratorFunction}
        Let $x \in I$.
        By Lemma~\ref{SxIsPreciselyTheSetOfRationalsGreater/SmallerThanSomeReal}, $S_x$ is bounded below for both cases $c \circ c > c$ and $c \circ c < c$, namely $-\infty < \inf S_x$.
        Therefore, we define
        \begin{equation}
            g \colon I \to \mathbb{R}, \qquad x \mapsto \inf S_x.
        \end{equation}
        
    \begin{remark}
        As stated in Remark~\ref{remarkOnExponent}, this generator function $g$ is expected to return the ``best'' exponent $r$ as if $c^r$ is exactly equal to $x$ for each $x \in I$.
    \end{remark}
    
    \end{definition}
    
    \begin{lemma}
    \label{step1}
        Let \(x \in I\).
        For $m,n,k \in \mathbb{N}_+$, if $c^m = x^k \circ c^n$,  then $gx = \dfrac{m-n}{k}$.
    \end{lemma}
    
    \begin{proof}
        Let $r \coloneqq \dfrac{m-n}{k}$, and suppose $c^m = x^k \circ c^n$.
        The condition $c^m = x^k \circ c^n$ implies $r \notin S_x$, i.e., $c^{m} \lesseqgtr x^k \circ c^n$ holds.
        If \(r' \in \mathbb{Q}\) satisfies \(r' < r\), using Lemma~\ref{rationalsLemma}, we can write \(r' = \dfrac{m'-n}{k} < \dfrac{m-n}{k} = r\) and, hence, \(r' \notin S_x\).
        Hence, $r$ is a lower bound of $S_x$: $r \leq gx$.
       
        Let $\epsilon>0$.
        Choose \(l \in \mathbb{N}_+\) sufficiently large that \(\dfrac{1}{kl} < \epsilon\).
        Since \(c^m = x^k \circ c^n\), Lemma~\ref{lemma4} gives \(c^{ml} = x^{kl} \circ c^{nl}\).
        Since \(c^{ml+1} \gtrless c^{ml}\), we have
        \begin{equation}
            r'' \coloneqq \frac{ml+1 -nl}{kl} = r + \frac{1}{kl} < r + \epsilon
        \end{equation}
        such that \(r'' \in S_x\) since \(c^{ml+1} \gtrless x^{kl} \circ c^{nl}\).
        Hence, 
        \begin{equation}
            g x = \inf S_x \leq r'' < r + \epsilon.
        \end{equation}
        By Lemma~\ref{epsilonZeroLemma}, we conclude $g x \leq r$.
    \end{proof}

    \begin{remark}
        Recalling $c^{n+1} = \left(c^n\right)^1 \circ c$, we have $g c^n = \dfrac{(n+1)-1}{1} = n$ for any $n \in \mathbb{N}_+$.
        Particularly, when $n=1$, we obtain $gc = 1$.
    \end{remark}

    \begin{lemma}
    \label{step2}
        For any $x,y \in I$, $g(x \circ y) = gx + gy$.
        Consequently, the binary product $\circ$ is commutative: $x \circ y = y \circ x$.
    \end{lemma}

    \begin{proof}
        Let $\epsilon>0$, and $x,y \in I$.
        Select $r = \dfrac{m-n}{k} \in S_x$ and $s = \dfrac{m'-n}{k} \in S_y$ such that
        \begin{equation}
            gx \leq r < gx + \frac{\epsilon}{2}
            , \qquad
            gy \leq s < gy + \frac{\epsilon}{2}
        \end{equation}
        Then $c^m \gtrless x^k \circ c^n$ and $c^{m'} \gtrless y^k \circ c^n$ hold.
        Lemma~\ref{lemma4} implies $c^{m+m'} \gtrless x^{k} \circ y^{k} \circ c^{n+n}$ and $c^{m'+m} \gtrless y^{k} \circ x^{k} \circ c^{n+n}$.
        As shown in Lemma~\ref{lemma5},
        \begin{equation}
            \begin{cases}
                \left(x\circ y\right)^k \circ c^{2n}
                \leq \max\left\{ x^k \circ y^k, y^k\circ x^k\right\} \circ c^{2n} < c^{m+m'}, & c\circ c > c, \\
                \left(x\circ y\right)^k \circ c^{2n}
                \geq \min\left\{ x^k \circ y^k, y^k\circ x^k\right\} \circ c^{2n} > c^{m+m'}, & c\circ c < c.
            \end{cases}
        \end{equation}
        Hence, $r+s = \dfrac{m+m' - 2n}{k} \in S_{x \circ y}$, and
        \begin{equation}
            g(x \circ y) = \inf S_{x \circ y} \leq r+s < gx + gy + \epsilon. 
        \end{equation}
        By Lemma~\ref{epsilonZeroLemma}, $g(x \circ y) \leq gx+gy$.
        
        Conversely, let $r \leq gx$ and $s \leq gy$ such that $r = \dfrac{m-n}{k} \notin S_x$ and $s = \dfrac{m'-n}{k} \notin S_y$.
        Suppose 
        \begin{equation}
            gx - \frac{\epsilon}{2} < r \leq gx
            , \qquad
            gy - \frac{\epsilon}{2} < s \leq gy.
        \end{equation}
        We, then, have $c^m \lesseqgtr x^k \circ c^n$ and $c^{m'} \lesseqgtr y^k \circ c^n$.
        Using Lemma~\ref{lemma4} and Lemma~\ref{lemma5}, we obtain $c^{m+m'} \lesseqgtr (x\circ y)^k \circ c^{2n}$.
        Hence, the sum $r+s = \dfrac{m+m'-2n}{k} \notin S_{x\circ y}$ satisfies $r+s \leq g(x \circ y)$, and
        \begin{equation}
            gx + gy - \epsilon < r+s \leq g(x \circ y).
        \end{equation}
        By Lemma~\ref{epsilonZeroLemma}, $gx + gy \leq g(x \circ y)$.
    \end{proof}

    \begin{remark}
        We obtain $g c^{n+1} = g \left( c^n \circ c \right) = g c^n + g c$ for $n \in \mathbb{N}_+$.
        With the initial condition $g c = 1$, we obtain the consistent result: $g c^{n} = n$ for $n \in \mathbb{N}_+$.
    \end{remark}

    \begin{lemma}
    \label{step3}
        The generator $g$ is non-decreasing if \(c \circ c > c\), and non-increasing if \(c \circ c < c\).
    \end{lemma}

    \begin{proof}
        We prove the case \(c \circ c > c\); the case \(c \circ c < c\) follows by reversing the order on \(I\).
        
        Let $x,y \in I$ and suppose $x<y$.
        Let $\dfrac{m-n}{k} \in S_y$.
        Since $y>x$, by Lemma~\ref{lemma1} and Lemma~\ref{lemma4}, we have
        \begin{equation}
            c^m > y^k \circ c^n > x^k \circ c^n.
        \end{equation}
        Thus, $\dfrac{m-n}{k} \in S_x$, showing $S_y \subset S_x$ and $gy = \inf S_y \geq \inf S_x = gx$.
    \end{proof}

    \begin{lemma}
    \label{step4}
        The generator $g$ is continuous.
    \end{lemma}

    \begin{proof}
        We prove the case \(c \circ c > c\); the case \(c \circ c < c\) follows by reversing the order on \(I\).

        By the downward-closed complement property established in Lemma~\ref{SxIsPreciselyTheSetOfRationalsGreater/SmallerThanSomeReal}, for \(r \in \mathbb{Q}\):
        \begin{equation}
            r < gx \implies r \notin S_x,
            \qquad
            gx < r \implies r \in S_x.
        \end{equation}
        As shown in Lemma~\ref{step3}, $g$ is non-decreasing.
        Since \(g\) is monotone, every discontinuity is a jump discontinuity.
        Suppose \(g\) is discontinuous between \(x < y\).
        There exists an interval between \(gx\) and \(gy\) omitted by \(g [x,y]\).
        By density of \(\mathbb{Q}\), we can choose \(r \in \mathbb{Q}\) such that \(gx < r < gy\) with \(r \notin g [x,y]\).
        That is, for any $z \in [x,y]$, $gz \neq r$.
        Let $r = \dfrac{m-n}{k}$:
        \begin{equation}
                c^m > x^k \circ c^n,
                \qquad
                c^m \leq y^k \circ c^n.
        \end{equation}
        Since $\circ$ is continuous, there exists at least one $t \in I$ between $x$ and $y$ such that $t^k \circ c^n = c^m$.
        By Lemma~\ref{step1}, $gt = r$, which is absurd.
    \end{proof}

    \begin{lemma}
        The generator $g$ is a strictly monotone function.
    \end{lemma}

    \begin{proof}
        We prove the case \(c \circ c > c\); the case \(c \circ c < c\) follows by reversing the order on \(I\).
    
        Let $x<y$.
        Suppose, for contradiction, that $gx = a = gy$.
        By Lemma~\ref{step3}, there is an interval $L \subset I$ containing both $x$ and $y$ on which $g$ is a constant: \(L \coloneqq \left\{ t \in I \mid gt = a \right\}\). 
        Define
        \begin{equation}
            z \coloneqq \sup L,
        \end{equation}
        where \(\sup L \in \mathbb{R} \cup \{\infty\}\).
        We now consider the two exhaustive cases, \(z \in I\) and \(z \notin I\), and derive a contradiction in each.
        \begin{description}
            \item[$z \notin I$ case]
                Since \(L\) is an interval containing \(x\), and \(z = \sup L \notin I\) is the upper endpoint of \(I\), every \(u \in I\) with \(u > x\) belongs to \(L\).
                Since \(\left\{c^n \mid n \in \mathbb{N}_+\right\}\) is increasing toward the upper endpoint, choose \(n \in \mathbb{N}_+\) such that \(x < c^n < c^{n+1}\).
                Then \(c^n, c^{n+1} \in L\), so \(n = gc^n = a = gc^{n+1} = n+1\), a contradiction.

           \item[$z \in I$ case]
               By Lemma~\ref{step4}, \(g\) is continuous.
               Since \(z=\sup L\), we can choose a convergent sequence in \(L\):
               \(w_n \dashrightarrow z\) as \(n \dashrightarrow \infty\).
               Hence, \( a=\lim_{n\to\infty}gw_n =g\lim_{n\to\infty}w_n =gz\).
           
               Now, \(x<y\) implies \(x\circ z<z\circ z\) by Lemma~\ref{lemma1}.
               As shown in Lemma~\ref{lemma2}, there is \(n\in\mathbb N_+\) such that
               \(x_n=x\circ c^n>z\circ z\) and \(c^n>z\).
               By continuity of \(\circ\), there is a \(t\in I\) between \(z\) and \(c^n\)
               such that \(x\circ t=z\circ z\).
               Since \(z=\sup L\) and \(z<t\), such \(t\) is not in \(L\).
           
               By Lemma~\ref{step2}, \(gt=a\), since
               \begin{equation}
                   a+gt=gx+gt=g(x\circ t)=g(z\circ z)=2gz=2a.
               \end{equation}
               Thus \(t\in L\), a contradiction. 
        \end{description}
        As shown in Lemma~\ref{step3}, we conclude $gx \leq gy$ but $gx \neq gy$.
        Hence, $g$ is strictly monotone, $gx < gy$ for $x<y$.
    \end{proof}

    Thus, what we established is the following theorem, originally proven by Acz\'el~\cite{aczel1948operations}:

    \begin{theorem}[Acz\'el's General Representation Theorem for Binary Products]
    \label{AGRT}
        If a binary product on an interval $I$, $\circ \colon I\times I \to I$ is associative, cancellative, and continuous, there exists a continuous, strictly monotone bijective generator function $g \colon I \to J$ such that $g (x \circ y) = gx + gy$, where $J$ is a real interval:
        \begin{equation}
            x \circ y = g^{-1}(gx + gy).
        \end{equation}
        Consequently, the binary product is indeed commutative.
        
        Craigen and P{\'a}les further show that, after reversing the order and rescaling the generator if necessary, its range may be chosen canonically as:
        \begin{equation}
            \mathbb{R}, \quad
            [0, \infty), \quad
            (0, \infty), \quad
            [1, \infty), \quad
            (1, \infty).
        \end{equation}
    \end{theorem}

\nocite{*}
\bibliographystyle{plain}
\bibliography{ref}

\end{document}